\documentclass[letterpaper,11pt]{article}
\usepackage[dvipsnames,svgnames,table]{xcolor}
\usepackage{graphicx}
\usepackage{tikz}
\usetikzlibrary{positioning, backgrounds, arrows.meta}

\usepackage[colorinlistoftodos,prependcaption,textsize=tiny]{todonotes}

\usepackage[margin=1in]{geometry}
\usepackage{microtype}
\usepackage{silence}
\usepackage{mathtools}
\usepackage{amsmath}
\usepackage{amssymb}
\usepackage{amsthm}
\usepackage{thm-restate}
\usepackage{bbm}

\allowdisplaybreaks
\usepackage{enumitem}
\usepackage{fancybox}
\usepackage{comment}
\usepackage{soul}
\usepackage[ruled, vlined, linesnumbered]{algorithm2e}
\DontPrintSemicolon
\SetAlgoSkip{bigskip}
\usepackage{subcaption}
\usepackage{float}

\usepackage[nottoc,numbib]{tocbibind}
\usepackage[
  backend=biber,
  style=alphabetic,
  sortcites=true,
  sorting=ynt,
  backref=true,
  natbib=true,
  maxbibnames=99,
  maxcitenames=99,
  maxalphanames=3,
  minalphanames=3
]{biblatex}
\AtBeginBibliography{\setlength{\emergencystretch}{1em}}

\usepackage{nameref}
\usepackage[
  linktocpage=true,
  colorlinks,
  linkcolor=Teal,
  citecolor=Teal,
  bookmarks,
  bookmarksopen,
  bookmarksnumbered
]{hyperref}
\usepackage{cleveref}

\newtheorem{theorem}{Theorem}[section]

\newtheorem{corollary}[theorem]{Corollary}
\newtheorem{lemma}[theorem]{Lemma}

\newtheorem{openproblem}{Open Problem}

\newtheorem{property}[theorem]{Property}

\newtheorem*{theorem*}{Theorem}
\newtheorem*{corollary*}{Corollary}
\newtheorem*{conjecture*}{Conjecture}
\newtheorem*{lemma*}{Lemma}
\newtheorem*{thm*}{Theorem}
\newtheorem*{prop*}{Proposition}
\newtheorem*{obs*}{Observation}
\newtheorem*{definition*}{Definition}

\newtheorem*{remark*}{Remark}
\newtheorem*{rec*}{Recommendation}

\newenvironment{fminipage}%
  {\begin{Sbox}\begin{minipage}}%
  {\end{minipage}\end{Sbox}\fbox{\TheSbox}}

\def\defeq{\stackrel{\mathrm{def}}{=}}

\def\abs#1{\left|#1  \right|}

\def\norm#1{\left\| #1 \right\|}

\def\calF{\mathcal{F}}

\def\aa{\pmb{\mathit{a}}}

\newcommand\dd{\boldsymbol{\mathit{d}}}
\newcommand\ee{\boldsymbol{\mathit{e}}}

\newcommand\ww{\boldsymbol{\mathit{w}}}
\newcommand\yy{\boldsymbol{\mathit{y}}}

\newcommand\xx{\boldsymbol{\mathit{x}}}

\newcommand\veczero{\boldsymbol{0}}
\newcommand\vecone{\boldsymbol{1}}

\renewcommand\AA{\boldsymbol{\mathit{A}}}

\newcommand\DD{\boldsymbol{\mathit{D}}}
\newcommand\EE{\boldsymbol{\mathit{E}}}

\newcommand\II{\boldsymbol{\mathit{I}}}

\newcommand\NN{\boldsymbol{\mathit{N}}}
\newcommand\MM{\boldsymbol{\mathit{M}}}
\newcommand\LL{\boldsymbol{\mathit{L}}}
\newcommand\PP{\boldsymbol{\mathit{P}}}

\newcommand\TT{\boldsymbol{\mathit{T}}}

\newcommand\WW{\boldsymbol{\mathit{W}}}
\newcommand\VV{\boldsymbol{\mathit{V}}}

\newcommand\ZZ{\boldsymbol{\mathit{Z}}}

\newcommand{\E}[1]{\mathop{{}\mathbb{E}}\left[#1\right]}

\DeclareMathOperator*{\diag}{diag}

\DeclareMathOperator{\polylog}{polylog}

\renewcommand{\hat}{\widehat}
\renewcommand{\tilde}{\widetilde}

\DeclareFontFamily{U}{mathb}{\hyphenchar\font45}
\DeclareFontShape{U}{mathb}{m}{n}{<5> <6> <7> <8> <9> <10> gen * mathb
<10.95> mathb10 <12> <14.4> <17.28> <20.74> <24.88> mathb12}{}
\DeclareSymbolFont{mathb}{U}{mathb}{m}{n}
\DeclareMathSymbol{\rcirclearrow}{\mathbin}{mathb}{'367}
\DeclareFontShape{OT1}{cmr}{m}{scit}{<->ssub*cmr/m/sc}{}

\newif\ifrandom
\randomtrue

\newcommand{\poly}{{\mathrm{poly}}}

\newcommand{\todolater}[1]{}

\DeclareUnicodeCharacter{2113}{$\ell$}

\DeclareMathOperator{\vol}{\mathbf{vol}}
\DeclareMathOperator{\Del}{Del}
\DeclareMathOperator{\Rep}{Rep}
\newcommand{\RefreshVertex}{\textsc{RefreshVertex}}
\newcommand{\ERefreshVertex}{\textsc{ExactRefreshVertex}}
\newcommand{\Initialize}{\textsc{InitializeSparsifier}}
\newcommand{\ProcessDeletion}{\textsc{ProcessDeletion}}
\newcommand{\Repair}{\textsc{Repair}}
\DeclareMathOperator{\Bernoulli}{Bernoulli}

\title{Adaptive Sparsifier Revisited: $(1 \pm \epsilon)$-Approximate, Fast, and Simple}

\author{
    Maximilian Probst Gutenberg\thanks{The research leading to these results has received funding from the starting grant “A New Paradigm for Flow and Cut Algorithms” (no. TMSGI2 218022).} \\
    ETH Zurich \\
    \footnotesize{\texttt{maximilian.probst@inf.ethz.ch}}
    \and
    Yu-Cheng Yeh \\
    ETH Zurich \\
    \footnotesize{\texttt{yuyehy@student.ethz.ch}}
    \and
    Gernot Zöcklein\footnotemark[1] \\
    ETH Zurich \\
    \footnotesize{\texttt{gernot.zoecklein@inf.ethz.ch}}
}
\date{}

\usepackage{lipsum}
\setlipsum{%
  par-before = \begingroup\color{gray},
  par-after = \endgroup
}

\begin{document}
\pagenumbering{gobble}

\maketitle

\begin{abstract}
    In this article, we show how to maintain a spectral sparsifier of an $n$-vertex fully-dynamic graph $G$ where updates are generated by an adaptive adversary. Our algorithm achieves the strongest guarantees that one can hope for: 1) a $(1\pm\epsilon)$ approximation, 2) near-optimal sparsity $\tilde{O}_{\epsilon}(n)$, and 3) it runs in polylogarithmic time per update. Previously, such a result was only known under the much weaker oblivious adversary assumption [FOCS'16], or with a much looser $\tilde{O}(1)$ approximation [ICALP'22].

    Our main technical contribution is a powerful framework for analyzing the vertex-refresh process of [ICALP'22], which resamples all edges incident to a vertex simultaneously. Casting this process as a contractive matrix martingale, we show that tightly controlling the variance of the edge samples suffices for a $(1\pm\epsilon)$-approximation. We then introduce local counters $a_u$ for each vertex and show that if they remain bounded, global variance is controlled. The key insight is that, in the contractive martingale, refreshing a vertex $u$ erases all variance previously accumulated there. Consequently, a few carefully chosen vertex refreshes suffice to keep all counters $a_u$ suitably bounded. Thus, our new algorithm keeps variance and hence approximation tightly controlled, no matter how the adversary adapts.
\end{abstract}

\vfill

\pagebreak
\pagenumbering{arabic}

\section{Introduction}

\textit{Spectral sparsification} is a technique for compressing a graph while preserving its spectral properties, i.e., the spectrum of the associated graph Laplacian. It is a central tool in modern graph algorithms and a key building block in recent breakthroughs for solving Laplacian systems and random walks \cite{koutis2014approaching,kyng2016approximate, cohen2016faster,cohen2017almost,durfee2019fully, chen2020fast, kyng2022derandomizing}, and flow and cut problems \cite{madry2010fast,sherman2013nearly,van2021minimum, chuzhoy2020deterministic, gao2023fully, van2022faster, chen2025maximum,van2024almost, van2025parallel}.

\paragraph{Static Algorithms.} 

The notion of spectral sparsifiers was introduced by \citet{spielman2011spectral}. Formally, let $G = (V, E, \ww)$ be an undirected graph with $n$ vertices and $m$ edges. We say a re-weighted subgraph $H = (V, E', \ww') \subseteq G$ is a \textit{$(1 \pm \epsilon)$-spectral sparsifier} if for all $\xx \in \mathbb{R}^V$, 
\begin{equation}
    \label{eq:spectral_sparsifier}
    (1 - \epsilon)\xx^\top\LL_G\xx \leq \xx^\top\LL_H\xx \leq (1 + \epsilon)\xx^\top\LL_G\xx,
\end{equation}
where $\LL_G$ and $\LL_H$ are the Laplacian matrices of $G$ and $H$, respectively. Thus, a spectral sparsifier approximately preserves the same Laplacian eigenvalues, effective resistance, and even all cut values\footnote{This can be seen by considering the indicator vector $\xx = \vecone_S$ of each cut $S \subseteq V$.}. It is known\footnote{We use the $\tilde{O}(\cdot)$ and $O_\epsilon(\cdot)$ notations to suppress the $\polylog(m, \epsilon^{-1})$ and $\poly(\epsilon^{-1})$ factors, respectively. We henceforth assume that all weights are polynomially bounded in $n$.} that a $(1 \pm \epsilon)$-spectral sparsifier with $\tilde{O}_\epsilon(n)$ edges can be constructed in $\tilde{O}(m)$ time \cite{spielman2011spectral,spielman2008graph,koutis2012improved}, and another line of research \cite{batson2009twice,lee2017sdp,lee2018constructing,jambulapati2024linear} even proved the existence of exact-linear ($O_\epsilon(n)$ edges) spectral sparsifiers, which can be computed in $\tilde{O}_\epsilon(m)$ time.

\paragraph{Dynamic Algorithms.}

More recently, spectral sparsification has also been studied in the \emph{dynamic graph setting}. That is, given a graph $G$ undergoing edge insertions and deletions, we want to maintain a spectral sparsifier $H$ that matches the sparsity of the static setting ($\tilde{O}_\epsilon(n)$ edges) and processes each update to $G$ in polylogarithmic time. The study of fully dynamic spectral sparsifiers was initiated by \cite{abraham2016fully}, whose algorithm maintains a $(1 \pm \epsilon)$-spectral sparsifier with near-optimal guarantees. However, this algorithm only works against an \textbf{oblivious adversary}, meaning that the edge update sequence needs to be fixed by the adversary before the algorithm starts.

Driven by recent applications to minimum-cost flow \cite{van2021minimum, gao2023fully, chen2025maximum, van2025parallel} and dynamic Laplacian solvers \cite{durfee2019fully, chen2020fast}, the research community has pushed towards algorithms that withstand an \textbf{adaptive adversary}, i.e., one that can formulate new updates based on the output of the algorithm, so that they can be used as black-box primitives inside larger solvers. Adaptive spectral sparsifiers were first studied by \cite{bernstein2022adaptive}, but they only achieved a $\tilde{O}(1)$-approximation with an amortized runtime guarantee. In fact, even for the simpler problem of maintaining a cut sparsifier, no algorithm is known to improve on the $\tilde{O}(1)$ approximation! In a very recent work \cite{meierhans2026expander}, the update time of \cite{bernstein2022adaptive} was de-amortized, and in \cite{goranci2026online}, a $(1 \pm \epsilon)$ approximation was obtained against an adaptive adversary for graphs undergoing insertions only. The central question in this line of work remains unresolved:

\begin{openproblem}
    \label{problem:adaptiveSparsifier}
    Is there a fully dynamic algorithm that maintains a
    $(1\pm\epsilon)$-spectral sparsifier with
    $\tilde{O}_\epsilon(n)$ edges against an adaptive adversary
    in $\poly(\log n,\epsilon^{-1})$ amortized update time?
\end{openproblem}

\paragraph{Our Contribution.}

We resolve \Cref{problem:adaptiveSparsifier} and give the first adaptive fully-dynamic spectral sparsification algorithm that achieves a $(1 \pm \epsilon)$-approximation.

\begin{restatable}{theorem}{main}
    \label{thm:main}
    Let $G$ be a fully-dynamic weighted graph with $n$ vertices. For any $\epsilon < \frac{1}{2}$, there exists an \textbf{adaptive} algorithm that, with high probability, maintains a $(1 \pm \epsilon)$-spectral sparsifier $H \subseteq G$ of size $\tilde{O}_\epsilon(n)$ using $\poly(\log m, \epsilon^{-1})$ amortized update time.
\end{restatable}

Our main technical contribution is a new analysis of adaptive resampling. We build on the vertex-refresh framework of \cite{bernstein2022adaptive}, in which some vertices are selected and have their incident edges resampled. The challenge is to control the spectral error when the adversary's updates depend on the current sparsifier. Our analysis tracks the matrix variance generated by resampling and uses vertex counters to trigger additional refreshes before this variance becomes too large. To bound the resulting error, we apply the extension of the matrix Freedman inequality developed by \cite{goranci2026online}, which accommodates the contractive operations induced by vertex refreshes. This yields a $(1 \pm \epsilon)$-approximation while preserving polylogarithmic amortized update time.

\section{Technical Overview}
\label{sec:overview}

For this section, we use $\dd_G(u)$ to indicate the degree of vertex $u$ in $G$. The adjacency matrix and degree matrix are denoted by $\AA_G$ and $\DD_G = \diag \dd_G$, respectively.

\subsection{A Brief Review of the Vertex-Refresh Framework} 

Our starting point is the framework of \citet{bernstein2022adaptive}, which achieves a $\tilde{O}(1)$-approximation against an adaptive adversary. Their framework reduces the problem to maintaining a sparsifier of an unweighted graph $G$ undergoing only edge deletions. The graph remains a $\tilde{\Omega}(1)$-expander throughout, and every vertex has degree in $[\Delta / \rho, \Delta]$ for some $\rho = \tilde{O}(1)$, where $\Delta$ is the initial maximal degree of $G$. We assume these properties for the remainder of the overview.

For a fixed graph satisfying these assumptions, independently sampling each edge with probability $p = \min\{1, \tilde{\Theta}_\epsilon(1 / \Delta)\}$ and assigning weight $1 / p$ to each sampled edge yields a $(1 \pm \epsilon)$-spectral sparsifier with $\tilde{O}_\epsilon(n)$ edges. In particular, each vertex is incident to only $\tilde{O}_\epsilon(1)$ sampled edges in expectation.

The sampling suggests maintaining the sparsifier by refreshing vertices. A \emph{refresh} of a vertex $u$ replaces the sampling decisions for all edges incident to $u$ by fresh, independent $\Bernoulli(p)$ samples. A natural first attempt is to refresh the endpoints of each deleted edge. However, when against an adaptive adversary, these refreshes can bias the sample. For example, fix an edge $vx$. If $vx$ is absent from the sparsifier, the adversary can delete another edge incident to $x$ to trigger a fresh sampling of $vx$. If $vx$ is already present, the adversary leaves it untouched. After this extra opportunity, the probability that $vx$ is present is $p + (1 - p)p$, rather than $p$. 

To foil the adversarial attack described above, \cite{bernstein2022adaptive} designed proactive resampling: when an edge $uv$ is deleted at time $t$, refresh $u$ and $v$ at times $t, t + 2^0$, $t + 2^1, \dots, t + 2^i, \dots$. Analytically, they showed that the update sequences can be partitioned into $O(\log n)$ phases, and in each phase, the adversary can only force oversampling of a particular edge $vx$ once. Therefore, no edge is sampled with probability larger than $O(p \cdot \log n)$, yielding a $\tilde{O}(1)$-approximation guarantee.

\subsection{Our Approach: A Fine-Grained Perspective of Vertex Refreshes}

For our analysis, we separate the Laplacian error into its degree and adjacency parts:
\[
    \LL_H - \LL_G = (\DD_H - \DD_G) - (\AA_H - \AA_G).
\]
We aim to keep both $\norm{\DD_H - \DD_G}$ and $\norm{\AA_H - \AA_G}$ at most $\eta\Delta$ for some choice of $\eta = \epsilon / \polylog n$, which implies that $H$ is a $(1 \pm \epsilon)$-spectral sparsifier if $G$ is an expander with near-uniform degrees. We note that this technique of separating the error into degree and adjacency terms is also applied in \cite{spielman2011spectral} for the static setting, whereas our analytical framework is completely different.

However, with the previous arguments, it is even unclear whether we can refine the analysis to preserve the vertex degrees $\DD$ with $(1 \pm \epsilon)$-approximation. On the other hand, vertex degrees are easy to check, so a viable strategy is to iteratively refresh vertices $u$ for which $|\dd_H(u) - \dd_G(u)| > \eta \Delta$ until no such vertex exists. The challenge, however, is to bound the number of such refreshes, as a priori we cannot seem to rule out the possibility that a refresh of a vertex recursively triggers new vertex refreshes of its neighbors. Surprisingly, as we will explain in \Cref{subsec:challenges}, a relatively simple argument shows that only a small number of vertex refreshes are required to fix degree violations.

A much more daunting challenge is to control the adjacency gap $\norm{\AA_H - \AA_G}$. In contrast to the degree violations, \textbf{it is unclear how one could even detect a violation of the adjacency gap efficiently!} Thus, we do not attempt to detect such violations, but instead rely on matrix concentration tools to show that the adjacency difference remains small throughout the process. 

Let us first gain more intuition by interpreting the vertex refreshes as a martingale. Let $\EE_i$ be the difference $\AA_H - \AA_G$ after $i$ steps of the vertex refresh algorithm, where we define a step as either the deletion of all edges incident to $u$ from $H$ and $G$, or as a new edge sample adding an edge $uv$ back into $G$ and into $H$ with probability $p$ (so that a vertex refresh of $u$ consists of $\dd_G(u)+1$ steps in the martingale). Let us first consider a resampling step of an edge $uv$. Suppose it is the $i$-th step in the martingale. Then adding the edge $uv$ to $G$ and resampling it into $H$ can be represented by the random variable
\[
    \ZZ_{uv} = \left(\frac{X_{uv}}{p} - 1\right)\left(\ee_u\ee_v^\top + \ee_v\ee_u^\top\right)
\]
where $X_{uv} \sim \Bernoulli(p)$, and then $\EE_{i + 1} = \EE_i + \ZZ_{uv}$. Using independence between samples, we obtain that $\E{\ZZ_{uv} \mid \EE_i} = \veczero$, which yields that the resampling steps satisfy the properties of a martingale. {Observe that it is crucial that edge $uv$ was removed from $G$ and $H$ before the resampling step to yield a mean-zero random variable $Z_{uv}$.}

To complete the setup of our martingale, it remains to analyze a step $i$ where all edges incident to the vertex $u$ that is refreshed are deleted. Formally, we can model the process as a step $\EE_{i+1} = \PP_{u^{\perp}} \EE_i\PP_{u^{\perp}}$ where $\PP_{u^{\perp}} = \II - \ee_u\ee_u^\top$ satisfies $\PP_{u^{\perp}}\PP_{u^{\perp}}^\top \preceq \II$. This matrix $\PP_{u^{\perp}}$ simply removes edges incident to $u$ and leaves all other edges in place. {But notably, this is not a mean-zero process!} However, since $\PP_{u^{\perp}}\PP_{u^{\perp}}^\top \preceq \II$, the step is \emph{contractive}, i.e. it can only decrease the norm $\|\AA_H - \AA_G\|$. Intuitively, it should therefore not obstruct our analysis, as it should rather only decrease the error. This was made formal in \cite{goranci2026online}, where the classic martingale matrix concentration inequalities \cite{freedman, tropp2011freedman} are extended to work with such contractions. 

To bound the error in the adjacency matrix, it now suffices, by \cite{goranci2026online}, to tightly control the accumulation of the variance terms $\E{\ZZ_{uv}^2 \mid \EE_i}$ over all steps $i$ associated with an edge resample. At this point, we observe that the variance can be controlled by maintaining a counter $a_v$ for each vertex $v$, which intuitively represents how severely a vertex is affected by the adversary. Refreshing a vertex $u$ resets $a_u = 0$ and increases the counters $a_v$ of all its neighbors $v \sim u$. From this, we can bound the variance by refreshing a vertex $u$ as long as its counter $a_u$ is too large. We believe that this step is \textbf{the most surprising in our analysis}: the contraction step erases old adjacency error accumulated at vertex $u$ upon a refresh, which gives us a way to keep the adjacency error locally controlled! This property could not be achieved by standard matrix concentration results; the contraction step is what establishes control and lets us reset the counters $a_u$.

In \Cref{subsec:challenges}, we prove that performing counter repairs only increases the total number of refreshes by a constant factor. Thus, our novel martingale analysis allows us to \textbf{track and control the variance of the adjacency matrix difference} while adding only a constant overhead to the number of refreshes. We next explain the challenges: bounding the number of degree repairs, a detailed account of controlling the variance via counters, and implementing these counters efficiently.

\subsection{Challenges towards an Efficient Algorithm}
\label{subsec:challenges}

\paragraph{Challenge \#1: Preserving the Degrees.}

As pointed out before, previous analysis fell short even of preserving degrees. Now, we explain how the degree difference $\norm{\DD_H - \DD_G}$ remains bounded by using a few targeted vertex refreshes. The algorithm is very simple: we keep refreshing a vertex $u$ such that $\abs{\dd_H(u) - \dd_G(u)} > \eta \Delta$, until no such vertex remains. By construction, we will have $\norm{\DD_H - \DD_G} \leq \eta\Delta$ after it terminates, so we only need to bound the number of such refreshes.

We start with a simple observation: by a Chernoff bound, after we initialize the sparsifier by sampling each edge independently with probability $p$, each vertex $v$ has a degree violation with probability at most $q = e^{-\Omega(\eta^2\Delta p)}$. Since $q \ll m^{-10}$ for a reasonable choice of $p$, a simple union bound establishes that no degree violation exists in the initial stage. If the adversary is oblivious, this argument can be further extended over a polynomially bounded number of graph updates through a union bound.

In the adaptive setting, however, such a straightforward extension of the analysis fails. Nevertheless, the above analysis yields a promising outline for a strengthened analysis. Assume for a moment that sampled degrees were independent (this is not true; they are highly correlated). Then, throughout the execution, $b$ degree violations occur with probability at most $q^b$. While this assumption is not true during initialization, we show that since refreshing a vertex introduces fresh, independent randomness to resample new edges into $H$, \textbf{any} fixed sequence consisting of $t$ edge deletions to $G$ has at most $b$ degree violations throughout, with probability at least $1 - q^b$. 

Now, setting $b = \Omega(t)$ yields a probability of at most $m^{-\Omega(t)}$. However, since there are at most $O(m)^{t}$ update sequences of $t$ steps, a simple union bound shows that \textbf{all} update sequences of length $t$ have fewer than $b$ degree violations with high probability. Thus, even if the adversary has access to all random bits (even future random bits), it cannot find a sequence that forces more than $b$ violations with high probability.

\paragraph{Challenge \#2: Controlling the Variance of the Adjacency Matrix.}

Next, we outline how we can use the counters $\{a_v\}_{v \in V}$ to track the variance. As discussed previously, we view the execution as a contractive martingale, i.e., each step can either be viewed as a contraction $\EE_{i + 1} = \PP_{u_i^\perp}\EE_i\PP_{u_i^\perp}$ or an edge sampling $\EE_{i + 1} = \EE_i + \ZZ_{u_iv_i}$. For coherence, we can always write $\EE_{i + 1} = \PP_{u_i^\perp}\EE_i\PP_{u_i^\perp} + \ZZ_{u_iv_i}$ by setting either $\ZZ_{u_iv_i} = \veczero$ (for contractions) or $\PP_{u_i^\perp} = \II$ (for sampling) when suitable.

To calculate the variance, let us define $\WW_i = \E{\ZZ_{u_iv_i}^2 \mid \EE_i}$ for each $i$ and record the cumulative variance as $\VV_{i + 1} = \PP_{u_i^\perp}\VV_i\PP_{u_i^\perp} + \WW_i$. Then \cite[Theorem 3.5]{goranci2026online} states that the norm $\norm{\EE_i}$ is always close to $0$ if both $\norm{\ZZ_{u_iv_i}}$ and $\norm{\VV_i}$ stay small. It is straightforward to show that the former is always at most $\frac{1}{p}$, but the behavior of $\VV_i$ largely depends on $\WW_i$. Therefore, we need a way to track and control it explicitly.

Fortunately, we can derive $\WW_i \preceq \frac{1}{p}(\ee_{u_i}\ee_{u_i}^\top + \ee_{v_i}\ee_{v_i}^\top)$, so $\VV_i$ is actually diagonal, and sampling the edge $uv$ is equivalent to adding $\frac{1}{p}$ to the $u$-th and $v$-th diagonal entries! The problem of bounding $\norm{\VV_i}$ can then be reduced to bounding each diagonal entry, whose behavior can be explicitly tracked according to the edge we sampled. This is where we introduce the counters $a_v$ to track the $v$-th diagonal entry. When an edge $uv$ is sampled because of refreshing $u$, we increase $a_v$ by $1$, and when we contract with respect to $\PP_{u^\perp}$, we reset $a_u = 0$. Because refreshing $u$ set its diagonal entry in $\VV_i$ to $\frac{1}{p} \cdot \dd_G(u)$, the counter ensures that the entry is at most $\frac{1}{p} \cdot (\Delta + a_u)$ after each step.

Now, controlling $\norm{\VV_i}$ becomes straightforward: we just refresh vertex $u$ whenever $a_u > 8\Delta$. This only increases the total number of refreshes by a constant factor, because every refresh increases the total counter value by at most $\Delta$ and each counter repair destroys at least $8\Delta$ of the mass.

\begin{restatable}{lemma}{fewCounterRepairs}
    \label{lem:few_counter_repairs}
    If the algorithm executes $r$ refreshes, then at most $\frac{1}{8}r$ of them are counter repairs.
\end{restatable}

\begin{proof}
    Let $f$ be the number of counter repairs. Initially, the total value $T$ of the counters is $0$. Refreshing any vertex $u$ increases $T$ by at most $\dd_G(u) \leq \Delta$, so the maximum value of $T$ is $r\Delta$. However, every counter repair at $u$ discards at least $8\Delta$ when resetting $a_u$, so $8f\Delta \leq r\Delta$.
\end{proof}

\paragraph{Challenge \#3: Efficient Implementation of Variance Counters.}

While the counters provide a simple way to control the variance, updating them when refreshing a vertex can take $O(\Delta)$ time, which is too slow for our needs ($\Delta$ can be polynomially large). Thus, we define an estimated counter $\hat{a}_v$ for each $v$, which works almost identically to $a_v$ but with a difference: when refreshing vertex $u$, instead of increasing the counters of all neighbors, we randomly pick only one of the neighbors $v$ and increase $\hat{a}_v$ by $\dd_G(u)$.

We show that performing counter refreshes based on $\{\hat{a}_v\}_{v \in V}$ is still sufficient to bound the adjacency matrix variance. While intuitively, a Chernoff-like bound should give the desired concentration, we need to be quite careful to avoid cyclic proof dependencies. To do so, we apply a stopped martingale argument to the difference $\hat{\aa} - \aa$ and again apply \cite[Theorem 3.5]{goranci2026online} to bound it. The proof is rather involved, and we defer the full details to \Cref{subsubsec:estimated_counters}.

\section{Preliminaries}

We assume the underlying graph $G = (V, E, \ww)$ has at most $m$ edges and $n$ vertices at any time. We say a graph is a multigraph if it contains parallel edges, and use $\mu_{uv}$ to denote the number of edges between vertices $u$ and $v$. We assume there are no self-loops, as they do not affect the sparsifiers. For any $u \in V$, $E(u)$ denotes the set of edges in $E$ incident to $u$. We write $u \sim v$ if $\mu_{uv} > 0$.

For a multigraph $G = (V, E, \ww)$ and any $u \in V$, we define $\dd_G(u) = \sum_{e \in E(u)} \ww(e)$ as the (weighted) degree of $u$ and write its degree matrix as $\DD_G = \diag \dd_G$. Its adjacency matrix is denoted by $\AA_G$, i.e., its $(u, v)$ entry is $\ww(uv)$. The Laplacian matrix of $G$ is defined as $\LL_G = \DD_G - \AA_G$. Note that $\LL_G \vecone = \veczero$.

For two symmetric matrices $\MM$ and $\NN$, we write $\MM \preceq \NN$ if $\xx^\top\MM\xx \leq \xx^\top \NN \xx$ for all vectors $\xx$. For a matrix $\TT$, we define its operator norm as $\norm{\TT} = \max_{\xx \neq \veczero} \frac{\norm{\TT\xx}_2}{\norm{\xx}_2}$. Note that if $\TT$ is symmetric, then $\norm{\TT}$ is its largest absolute eigenvalue $\max_i |\lambda_i(\TT)|$. We say a reweighted subgraph $H \subseteq G$ is a $(1 \pm \epsilon)$-spectral sparsifier of $G$ if $(1 - \epsilon)\LL_G \preceq \LL_H \preceq (1 + \epsilon)\LL_G$ (this is equivalent to \eqref{eq:spectral_sparsifier}).

The conductance of $G = (V, E, \ww)$ is denoted by $\phi(G)$ and measures how well-connected it is. Define $\vol(S) = \sum_{u \in S} \dd_G(u)$ and $\ww(S, V \setminus S) = \sum_{u \in S, v \in V \setminus S} \ww_{uv}$, then
\[
    \phi(G) = \min_{\emptyset \subsetneq S \subsetneq V} \frac{\ww(S, V \setminus S)}{\min\{\vol_G(S), \vol_G(V \setminus S)\}}.
\]
If $\phi(G) \geq \phi$, we say $G$ is a $\phi$-expander. The normalized Cheeger's inequality says that for any vector $\xx \perp \dd_G = \DD_G\vecone$, we have $\xx^\top \LL_G \xx \geq \frac{\phi(G)^2}{2} \xx^\top \DD_G \xx$. In this work, we will work on an expander since we only need to achieve an additive guarantee as follows.

\begin{property}
    Let $G$ be a $\phi$-expander such that all its vertex degrees are between $[\Delta / \rho, \Delta]$. Then for $\eta \leq \frac{\phi^2\epsilon}{2\rho}$, $\norm{\LL_H - \LL_G} \leq \eta\Delta$ implies that $H$ is a $(1 \pm \epsilon)$-spectral sparsifier.
\end{property}

\begin{proof}
    It suffices to prove \eqref{eq:spectral_sparsifier} for all $\xx \perp \vecone$ as $\LL_G\vecone = \veczero$. Let $\xx \perp \vecone$, $\alpha = \frac{\xx^\top\dd_G}{\vecone^\top\dd_G}$, and $\yy = \xx - \alpha\vecone$. Then we have $\norm{\yy}_2 \geq \norm{\xx}_2$ and $\yy \perp \dd_G$. Thus, Cheeger's inequality gives
    \[
        \epsilon\xx^\top\LL_G\xx = \epsilon\yy^\top\LL_G\yy \geq \frac{\phi^2\epsilon}{2}\yy^\top\DD_G\yy \geq \frac{\phi^2\Delta\epsilon}{2\rho}\norm{\yy}_2^2 \geq \eta\Delta\norm{\xx}_2^2 \geq \abs{\xx^\top(\LL_H - \LL_G)\xx}. \qedhere 
    \]
\end{proof}

\section{An adaptive spectral sparsifier algorithm}
\label{sec:main}

In this section, we prove the main theorem restated below.

\main*

\noindent Technically, we prove the following result that implies \Cref{thm:main} via the reduction of \cite{bernstein2022adaptive}\footnote{c.f. the \href{https://arxiv.org/abs/2004.08432v3}{extended arXiv version v3}, Theorem 5.2.}.

\begin{restatable}{theorem}{mainExpander}
    \label{thm:mainExpander}
    Let $G$ be an unweighted, \textbf{decremental} multigraph with $n$ vertices and accuracy $\eta < \frac{1}{2}$. Then, there is an \textbf{adaptive} algorithm that, with high probability, maintains a reweighted subgraph $H \subseteq G$ of size $\tilde{O}_\eta(n)$ using $\poly(\log m, \eta^{-1})$ amortized update time such that at all times
    \[
        \norm{\LL_H - \LL_G} \leq \eta\Delta,
    \]
    where $\Delta = \Delta_{\max}(G)$ is the largest degree of $G$ initially (and thus at all times).
\end{restatable}

\begin{proof}[Proof of \Cref{thm:main}.]
    Let $G$ be a decremental $\phi$-expander where every vertex degree remains in $[\Delta / \rho, \Delta]$ for some $\rho = \tilde{O}(1)$ throughout the process. When applying \Cref{thm:mainExpander} using $\eta = O\left(\frac{\epsilon \phi^2}{\rho}\right)$, the guarantees imply that the subgraph $H$ is a $(1 \pm \epsilon)$-spectral sparsifier of $G$ with high probability. 

    The black-box reduction of \cite{bernstein2022adaptive} reduces the problem of maintaining spectral sparsifiers of fully-dynamic weighted graphs to decremental $\tilde{\Omega}(1)$-expanders with near-uniform degrees, as assumed in \Cref{thm:mainExpander}, with only $\tilde{O}_{\epsilon}(1)$ additional overhead. Thus, combining both observations immediately yields \Cref{thm:main}. We note that while \Cref{thm:mainExpander} below only achieves the guarantee with probability at least $1 - m^{-9}$, it can be increased to $1 - m^{-C}$ for any constant $C$ by increasing the sampling probability $p$ by a constant factor. Thus, the additive guarantee holds simultaneously with high probability throughout every use of \Cref{thm:mainExpander} in the reduction using a union bound.
\end{proof}

We point out that both our algorithms and the framework in \cite{bernstein2022adaptive} work against a stronger adversary called randomness-adaptive \cite{nanongkai2017dynamic}. That is, the edge deletions can be chosen adaptively based on the current sparsifier and all past (but not future) randomness used by the algorithm.

\subsection{The algorithm}

Now, we start explaining \Cref{thm:mainExpander}. We assume the underlying graph $G$ is decremental and has a degree upper bound $\Delta = \Delta_{\max}(G)$, and our goal is to maintain a subgraph $H \subseteq G$ such that $\norm{\LL_H - \LL_G} \leq \eta \Delta$. We call $H$ an \textit{additive sparsifier} (or just a ``sparsifier'' when the context is clear). For simplicity and without loss of generality, we additionally assume $G$ is connected, so $m \geq n - 1$.

To initialize the sparsifier $H$, we call $\Initialize(G)$ (\Cref{alg:initialize}), which returns a subgraph $H$ by sampling each edge independently with probability $p = \tilde{O}_\eta\left(\frac{1}{\Delta}\right)$ and reweighting each sampled edge by $\frac{1}{p}$. We also assign a counter $\hat{a}_v$ to each vertex $v$, initially set to $0$.

\begin{algorithm}[H]
    \caption{$\Initialize(G = (V, E))$}
    \label{alg:initialize}
    $p \gets \min\left\{1, 10^4 \cdot \frac{1}{\Delta} \cdot \eta^{-2}\log^2 m\right\}$, $E' \gets \emptyset$, $\ww' = \veczero^E$, $H = (V, E', \ww')$. \;
    Sample each edge $e$ independently w.p.\ $p$. If sampled, add $e$ to $E'$ and set $\ww'(e) = \frac{1}{p}$. \;
    For each $v \in V$, set $\hat{a}_v \gets 0$. \;
    $\Repair(G, H, \{\hat{a}_v\})$ \tcp*[r]{\Cref{alg:repair}}
    \Return $H$ and $\{\hat{a}_v\}_{v \in V}$. \;
\end{algorithm}

After the sampling, we immediately call $\Repair(\cdot)$ of \Cref{alg:repair} to trigger a repair loop\footnote{Note that even without this repair loop, the initial sampling already yields an additive sparsifier with high probability. We include this repair so that the analysis can be done together with the remaining process.} consisting of a sequence of $\RefreshVertex(\cdot)$. A vertex can be refreshed due to a high counter (a variance/counter repair) or a large degree difference (a degree repair).

\begin{algorithm}[H]
    \caption{$\Repair(G, H, \{\hat{a}_v\})$}
    \label{alg:repair}

    \SetKwProg{Fn}{Function}{:}{}

    \While(\tcp*[f]{Variance repair}){the vertex $w$ with the maximum counter $\hat{a}_w \geq 8\Delta$}{ \label{ln:counter_refresh}
        $\RefreshVertex(w)$. \;
    }
    \While(\tcp*[f]{Degree repair}){there is a vertex $w'$ such that $|\dd_H(w') - \dd_G(w')| > \frac{1}{2}\eta\Delta$}{
        $\RefreshVertex(w')$. \;
        \lIf{the vertex $x$ with the maximum counter $\hat{a}_x \geq 8\Delta$}{
            Go back to Line~\ref{ln:counter_refresh}.
        }
    }

    \BlankLine
    \BlankLine

    \Fn{$\RefreshVertex(u)$}{
        Set $\hat{a}_u \gets 0$. \;
        If $\dd_G(u) > 0$, randomly draw an edge $e = uv \in E(u)$ and set $\hat{a}_v \gets \hat{a}_v + \dd_G(u)$.\;
        $\ww'(E'(u)) \gets \veczero$, $E' \gets E' \setminus E'(u)$. \;
        Sample each $e \in E(u)$ independently w.p.~$p$. If sampled, add $e$ to $E'$ and set $\ww'(e) = \frac{1}{p}$. \;
    }
\end{algorithm}

Lastly, upon deleting edge $e$, we perform $\ProcessDeletion(e)$ of \Cref{alg:process_deletion}, which simply calls $\Repair(\cdot)$ after refreshing an endpoint. Thus, there are three types of vertex refreshes.

\begin{algorithm}[H]
    \caption{$\ProcessDeletion(e = uv)$}
    \label{alg:process_deletion}
    $E = E \setminus \{e\}$ \;
    Choose an endpoint $u$ deterministically, then $\RefreshVertex(u)$. \tcp*[r]{Mandatory repair}
    $\Repair(G, H, \{\hat{a}_v\})$. \;
\end{algorithm}

The rest of the section analyzes \Cref{alg:initialize,alg:repair,alg:process_deletion}. Throughout this section, we will assume $p = 10^4 \cdot \frac{1}{\Delta} \cdot \eta^{-2}\log^2 m$ since $p = 1$ implies that $H = G$ and $G$ is sparse, so the results trivially hold.

\subsection{Bounding the number of repairs}

Suppose the graph undergoes $t$ edge deletions so far. Let $r$ be the total number of vertex refreshes we perform after processing all $t$ deletions, and set $f$ and $b$ as the number of counter repairs and degree repairs, respectively. Since there are exactly $t$ mandatory repairs, we have $r = t + f + b$.

As proved in \Cref{sec:overview}, counter repairs only account for a small fraction of all refreshes.

\fewCounterRepairs*

We show that $b \leq t + O(1)$, and thus $r = O(t)$, with high probability. At first glance, it seems delicate to directly analyze an adaptive sequence, as the adversary may target the deletions that trigger many degree repairs. However, we can take a static view: no matter how adaptively the adversary behaves, the resulting execution must follow some fixed sequence of deletions and refreshes. Crucially, along any fixed sequence, every degree repair immediately resamples all incident edges with fresh random bits, so the sets of bits witnessing different degree violations are disjoint and mutually independent. Thus, any fixed sequence with $b$ degree repairs occurs with probability $m^{-\Omega(b)}$, and a union bound over all possible sequences rules out large $b$ against any adaptive adversary.

Let us formally define what constitutes an execution. Before the algorithm starts, we can assume the randomness that will be used by the algorithm is fixed. That is, each edge $e$ gets an infinite sequence of independent random bits $X_{e, 0}, X_{e, 1}, \dots$, each drawn according to a $\Bernoulli(p)$ distribution. The sequences then determine the sampling outcome of the future refreshes: $X_{e, 0}$ determines whether $e$ is sampled into $H$ in $\Initialize(G)$, and whenever an endpoint is refreshed, we replace the current active bit $X_{e, i}$ with $X_{e, i + 1}$ to simulate a resample. Similarly, we assign an infinite sequence of independent random numbers $Y_{v, 1}, \dots$ to each vertex $v$, which will be used in $\RefreshVertex(v)$ to sample\footnote{Note that before the algorithm starts, we do not know $E(v)$ at each step when we fix $\{Y_{v, i}\}_i$. A solution is to choose each $Y_{v, i}$ uniformly from $[0, 1)$, then decide the sampling outcome based on some edge ordering.} and increase a neighboring counter.

Once the random sequences are predetermined, we can assume without loss of generality that the algorithm execution, including the deletions chosen by the adversary, becomes deterministic (since any randomized adversary is a distribution over deterministic ones). To make it more precise, we represent an execution of the algorithm by a transcript of $r$ operations $(\tau_1, \dots, \tau_r)$, where each operation can be of two types:
\begin{itemize}
    \item $\tau_i = \Del(e, u)$: the adversary deletes $e$ and its endpoint $u$ undergoes a mandatory refresh; or
    \item $\tau_i = \Rep(v, \textsf{R})$ where $\textsf{R} \in \{\textsf{C}, \textsf{D}\}$: perform a counter repair ($\textsf{C}$) or a degree repair ($\textsf{D}$) on $v$.
\end{itemize}
Thus, any algorithm execution corresponds to a transcript.

\begin{lemma}
    \label{lem:degree_refreshes}
    Suppose $G$ undergoes $t$ adaptive edge deletions. With probability at least $1 - m^{-10}$, the algorithm performs fewer than $2t + 3$ vertex refreshes in total.
\end{lemma}

\begin{proof}
    Consider a transcript prefix $S$ consisting of at most $t$ edge deletions and $r$ refreshes. After fixing the random tapes $\mathcal{X} = \{X_{e, i}\}_{e \in E, i \geq 0} \cup \{Y_{v, i}\}_{v \in V, i \geq 1}$, we want to calculate how likely $S$ is executed by our algorithm. To do so, we say $S$ is \textbf{realized} if it satisfies \Cref{lem:few_counter_repairs}, and at every step $i$ where $\tau_i = \Rep(u, \textsf{D})$, the sampling outcomes determined by $\mathcal{X}$ actually cause a degree failure $|\dd_H(u) - \dd_G(u)| > \frac{1}{2}\eta\Delta$. If $S$ is the prefix of an actual algorithm execution, it must be realized.

    Let $\mathcal{B}_r$ be the event that the algorithm performs at least $r$ vertex refreshes against any adaptive adversary giving $t$ edge deletions. If $\mathcal{B}_r$ occurs, the first $r$ refreshes of the algorithm must correspond to a transcript prefix $S$ that is realized. Define $\mathcal{S}_{\leq t, r}$ as the set of transcripts consisting of at most $t$ deletions and $r$ refreshes, then
    \begin{equation}
        \label{eq:union_bound}
        \mathcal{B}_r \subseteq \bigcup_{S \in \mathcal{S}_{\leq t, r}} \{\text{$S$ is realized}\} \quad \implies \quad \Pr[\mathcal{B}_r] \leq \sum_{S \in \mathcal{S}_{\leq t, r}} \Pr[\text{$S$ is realized}].
    \end{equation}
    
    Now, we bound the probability that any $S \in \mathcal{S}_{\leq t, r}$ is realized. Since $S$ decides the sequence of vertex refreshes, the current random variable $X_{e, i}$ used by each edge $e$ at any given time is predetermined. For every step where $S$ claims a degree repair at vertex $u$, we perform a test checking if $|\dd_H(u) - \dd_G(u)| > \frac{1}{2}\eta\Delta$. Crucially, because a vertex refresh replaces the current random variables of incident edges, the random variables involved in any two degree tests are disjoint, so any two degree tests are independent. For a vertex $u$ being tested, let $Z = \sum_{e \in E(u)} X_{e, j_e}$ be the number of incident edges being sampled, so that $\dd_H(u) = \frac{1}{p}Z$. Applying Bernstein's inequality gives
    \begin{multline*}
        \Pr\left[|\dd_H(u) - \dd_G(u)| > \frac{1}{2}\eta\Delta\right] = \Pr\left[|Z - \E{Z}| > \frac{1}{2}\eta p \Delta\right] \\ \leq 2\exp\left(-\frac{\frac{1}{4}\eta^2p^2\Delta^2}{2p\dd_G(u) + \frac{2}{3} \cdot \frac{1}{2}\eta p\Delta}\right) \leq 2\exp\left(-\frac{\eta^2p\Delta}{8 + \frac{4}{3}\eta}\right) \leq 2\exp\left(-1000\log^2 m\right) < m^{-16}.
    \end{multline*}
    Thus, the probability that $S$ is realized is less than $m^{-16b}$.

    We conclude the proof by completing the union bound of \eqref{eq:union_bound} for $r = 2t + 3$. By \Cref{lem:few_counter_repairs}, any realized $S \in \mathcal{S}_{\leq t, r}$ must do $b \geq \frac{7}{8}r - t > \frac{7}{8}r - \frac{1}{2}r = \frac{3}{8}r$ degree repairs. There are $2m$ possible $\Del(e, u)$ and $2n$ possible $\Rep(v, \textsf{R})$ operations, so there are at most $(2m + 2n)^r \leq m^{2r}$ possible execution sequences in $\mathcal{S}_{\leq t, r}$. Thus,
    \[
        \Pr[\mathcal{B}_{2t + 3}] \leq m^{-16b} \cdot m^{2r} \leq m^{-4r} \leq m^{-12} < m^{-10}.
    \]
    Thus, no matter how the adversary chooses the deletion sequence, there are fewer than $2t + 3$ total vertex refreshes with probability at least $1 - m^{-10}$.
\end{proof}

\subsection{Bounding the additive error}

Next, we bound the error $\norm{\LL_H - \LL_G}$. We have
\[
    \norm{\LL_H - \LL_G} = \norm{(\DD_H - \AA_H) - (\DD_G - \AA_G)} \leq \norm{\DD_H - \DD_G} + \norm{\AA_H - \AA_G},
\]
so it suffices to bound the norm differences of $\DD$ and $\AA$ within $\frac{1}{2}\eta\Delta$. After every repair, the degree bound obviously holds since it terminates only when $|\dd_H(u) - \dd_G(u)| \leq \frac{1}{2}\eta \Delta$ for every $u \in V$. Thus, we focus on bounding the adjacency error.

\subsubsection{Viewing the algorithm as a contractive martingale}
\label{subsubsec:contractive_martingale}

For the analysis, we view the algorithm as a sequence of \textit{contractions}\footnote{This differs from graph contractions; vertices are never merged.} and \textit{edge samplings}, where a contraction removes all edges incident to a vertex. We call each operation a \textbf{step}. For example, $\RefreshVertex(v)$ is equivalent to contracting $v$ then sampling each incident edge, so it consists of $1 + \dd_G(v)$ steps. On the other hand, $\Initialize(G)$ is equivalent to performing $m$ steps before doing the initial repair. Viewing them (instead of $\RefreshVertex(\cdot)$) as a single step has two benefits: we don't need to analyze the initialization separately, and partitioning the execution into smaller steps gives a better error bound, as we will see later.

\begin{lemma}
    \label{lem:number_of_steps}
    With probability at least $1 - m^{-10}$, the algorithm terminates in at most $8m^2$ steps.
\end{lemma}

\begin{proof}
    From \Cref{lem:degree_refreshes}, the algorithm performs less than $2m + 3$ vertex refreshes with probability at least $1 - m^{-10}$. The initial sampling takes $m$ steps, and each following refresh consists of at most $1 + \Delta$ steps, so the total number of steps is $m + (2m + 3)(1 + \Delta) < 8m^2$.
\end{proof}

Now, let $\EE_i$ be the adjacency gap $\AA_H - \AA_G$ after step $i$. Ideally, we want to make every step zero-mean (condition on the previous states), so that $\{\EE_i\}_i$ can form a matrix martingale and enjoy various concentration bounds. While this is true for edge sampling, we cannot guarantee this for a contraction because deleting edges incident to a vertex is a fixed operation. However, at least intuitively, a contraction removes previous randomness and reduces the variance, which can only help with the concentration. This can be formalized in the following lemma.

\begin{lemma}[Contractive Freedman's inequality {\cite[Theorem 3.5]{goranci2026online}}]
    \label{lem:contractive_freedman}
    Suppose $\{\calF_i\}_{0 \leq i \leq N}$ is a filtration and $\EE_0 = \VV_0 = \veczero \in \mathbb{R}^{d \times d}$. For each $i \leq N$, let $\PP_i, \WW_i \in \mathbb{R}^{d \times d}$ be $\calF_{i - 1}$-measurable matrices where $\WW_i$ is symmetric and $\PP_i\PP_i^\top \preceq \II_d$. Let $\ZZ_i$ be an $\calF_i$-measurable symmetric random matrix with $\E{\ZZ_i \mid \calF_{i - 1}} = \veczero$ and $\E{\ZZ_i^2 \mid \calF_{i - 1}} \preceq \WW_i$. For the process defined by
    \[
        \EE_i = \PP_i\EE_{i - 1}\PP_i^\top + \ZZ_i, \quad \VV_i = \PP_i\VV_{i - 1}\PP_i^\top + \WW_i,
    \]
    if $\norm{\ZZ_i} \leq R$ for each $i \leq N$, then for every $\tau \geq 0$,
    \[
        \Pr\left[\exists i \leq N \colon \norm{\EE_i} \geq \tau \wedge \norm{\VV_i} \leq \sigma^2\right] \leq 2d(N + 1)\exp\left(-\frac{\tau^2}{2\sigma^2 + \frac{2}{3}R\tau}\right).
    \]
\end{lemma}

Let us write $\{\EE_i\}_i$ in the form of \Cref{lem:contractive_freedman}. If step $i$ is contracting the vertex $u$, we can write $\EE_i = \PP_{u^{\perp}}\EE_{i - 1}\PP_{u^{\perp}}$ where $\PP_{u^{\perp}} = \PP_{u^{\perp}}^\top = \II - \ee_u\ee_u^\top$, and $\WW_i = \veczero$. If step $i$ is sampling the edge $e = uv$, we can write $\EE_i = \EE_{i - 1} + \ZZ_e$ where 
\[
    \ZZ_e = \left(\frac{X_e}{p} - 1\right)\left(\ee_u\ee_v^\top + \ee_v\ee_u^\top\right)
\]
for some $X_e \sim \Bernoulli(p)$ independent of previous randomness. Moreover, we have
\begin{equation}
    \label{eq:diagonal_process_w}
    \E{\ZZ_e^2 \mid \calF_{i - 1}} = \E{\left(\frac{X_e}{p} - 1\right)^2 \left(\ee_u\ee_u^\top + \ee_v\ee_v^\top\right)} \preceq \frac{1}{p}\left(\ee_u\ee_u^\top + \ee_v\ee_v^\top\right) \defeq \WW_i.
\end{equation}
Note that $\WW_i$ is symmetric, $\PP_{u^{\perp}}\PP_{u^{\perp}}^\top = \PP_{u^{\perp}} \preceq \II$, and $\E{\ZZ_e \mid \calF_{i - 1}} = \veczero$ because $\E{X_e} = p$, so all requirements of \Cref{lem:contractive_freedman} are satisfied. Moreover, we choose\footnote{If we view a refresh as a single step instead, we need to set $R = \norm{\sum_{e \in E(u)} \ZZ_e}$, which can be as large as $\frac{\Delta}{p}$.} $R = \frac{1}{p}$ since $\norm{\ZZ_e} = \left|\frac{X_e}{p} - 1\right| \leq \frac{1}{p}$. In the next sections, we show how the counters $\{\hat{a}_v\}_{v \in V}$ control $\norm{\VV_i}$ and obtain a good $\sigma^2$.

\subsubsection{Warm up: bounding the variance using exact counters}
\label{subsubsec:warm_up}

According to \eqref{eq:diagonal_process_w}, both $\WW_i$ and $\VV_i$ are diagonal, so we can choose $\sigma^2$ as the largest diagonal entry of $\VV_i$. Moreover, sampling an edge $e = uv$ adds $\frac{1}{p}$ to the diagonal entries $\VV_{uu}$ and $\VV_{vv}$, while contracting a vertex $u$ resets the entry to $0$. Thus, the diagonal entries of $\VV_i$ can be maintained explicitly at every step.

Before analyzing the counters $\{\hat{a}_v\}_{v \in V}$ of \Cref{alg:repair}, we focus on a more intuitive but slower implementation. We replace $\{\hat{a}_v\}_{v \in V}$ with $\{a_v\}_{v \in V}$ and change all $\RefreshVertex(u)$ to $\ERefreshVertex(u)$, whose only difference is how we update the neighboring counters. Note that $\mu_{uv} \leq \Delta$ denotes the number of parallel edges between $u$ and $v$ in $G$.

\begin{algorithm}[H]
    \caption{$\ERefreshVertex(u)$}
    \label{alg:exact_refresh}
    Set $a_u \gets 0$. \;
    {\color{OrangeRed} For each $v$ incident to $u$, set $a_v \gets a_v + \mu_{uv}$}.\;
    $\ww'(E'(u)) \gets \veczero$, $E' \gets E' \setminus E'(u)$. \;
    Sample each $e \in E(u)$ independently w.p.~$p$. If sampled, add $e$ to $E'$ and set $\ww'(e) = \frac{1}{p}$. \;
\end{algorithm}

Since refreshing a vertex $u$ increases the diagonal entries $\VV_{vv}$ of all its neighbors $v$ by $\frac{\mu_{uv}}{p}$, $a_v$ captures the variance caused by neighboring refreshes.

\begin{lemma}
    \label{lem:counter_bounds_variance}
    After every step, we have $\VV_{vv} \leq \frac{1}{p}(a_v + \Delta)$ for every $v \in V$.
\end{lemma}

\begin{proof}
    \Cref{alg:initialize} starts by sampling each edge with probability $p$. During this process, we must have $\VV_{vv} \leq \frac{\dd_G(v)}{p} \leq \frac{\Delta}{p}$ for each $v$, so the claim holds. The remaining steps are all refreshes. For $\ERefreshVertex(u)$, contracting $u$ makes both $\VV_{uu} = a_u = 0$. After that, each incident edge is sampled exactly once. Across the $\mu_{uv}$ parallel edges between $u$ and $v$, $\VV_{vv}$ increases by $\frac{\mu_{uv}}{p}$ and $a_v$ increases by $\mu_{uv}$. The value of $\VV_{uu}$ is at most $\frac{\dd_G(u)}{p} \leq \frac{\Delta}{p}$ anytime before we finish the sampling. The claim follows.
\end{proof}

In \Cref{alg:repair}, we refresh a vertex $w$ whenever its counter $a_w \geq 8\Delta$. While $a_w$ may still increase even after it exceeds $8\Delta$, e.g., when a neighboring counter also exceeds $8\Delta$ and is refreshed before $w$, we can still show that $a_w = O(\Delta)$ at any time.

\begin{lemma}
    \label{lem:exact_counter_bound}
    At any time, any counter $a_v \leq 10\Delta$.
\end{lemma}

\begin{proof}
    Consider any $i$ such that every counter is below $8\Delta$ at step $i - 1$, but step $i$ makes a counter $a_w \geq 8\Delta$. Step $i$ can only be due to a mandatory or degree repair. After this repair, no counter exceeds $8\Delta + \Delta = 9\Delta$, and we run a counter-repair loop until all counters are below $8\Delta$.

    We claim that in any counter-repair loop, any vertex can be refreshed at most once. If so, any counter $a_u$ cannot exceed $9\Delta + \dd_G(u) \leq 10\Delta$ because every neighbor $v$ can increase $a_u$ by $\mu_{uv}$ at most once, adding a total amount of at most $\dd_G(u)$ before $u$ is refreshed. This implies the lemma.

    Now, we prove the claim. Suppose the claim is false, and let $v^*$ be the first vertex being refreshed twice. When $v^*$ is refreshed the first time, $a_{v^*}$ is reset to $0$. To be refreshed the second time, $a_{v^*}$ must climb back to at least $8\Delta$ again, implying that at least a neighbor must be refreshed eight times before so. This contradicts the choice of $v^*$.
\end{proof}

From \Cref{lem:exact_counter_bound}, we can choose $\sigma^2 = \frac{11\Delta}{p}$ and already obtain a small adjacency error throughout the algorithm. However, \Cref{alg:exact_refresh} takes $O(\Delta)$ time, which is too slow. This is the reason we replace the counters with $\{\hat{a}_v\}_{v \in V}$ in our actual algorithm.

\subsubsection{Bounding the variance using estimated counters}
\label{subsubsec:estimated_counters}

Now, we analyze the original algorithm (\Cref{alg:initialize,alg:repair,alg:process_deletion}) that operates on $\{\hat{a}_v\}_{v \in V}$. To track the variance, we define true counters $\{a'_v\}_{v \in V}$ as follows. Initially, they are all $0$, and whenever a vertex $u$ is refreshed, we set $a'_u = 0$ and increase each neighboring counter $a'_v$ by $\mu_{uv}$. Thus, they work exactly the same as $\{a_v\}_{v \in V}$, except that they do not affect the algorithm (it is triggered by $\{\hat{a}_v\}_{v \in V}$ instead). Note that $\{a_v'\}_{v \in V}$ are only for analysis and are not stored during execution.

Just as in \Cref{lem:counter_bounds_variance}, we now have $\VV_{vv} \leq \frac{1}{p}(a'_v + \Delta)$ at any time, so it suffices to bound the maximum $a'_v$. We do so by first bounding $\hat{a}_v$, then showing that $a'_v$ and $\hat{a}_v$ only differ a little.

\begin{lemma}
    \label{lem:sampled_counter_bound}
    At any time, every estimated counter satisfies $\hat{a}_v < 9\Delta$.
\end{lemma}

\begin{proof}
    Initially, $\hat{a}_v = 0$ for all $v \in V$. Every refresh increases at most a counter $\hat{a}_v$, i.e., the counter of the chosen neighbor, so it can cause at most one counter to cross $8\Delta$. Once this happens, we will perform a counter repair on $v$ that resets $\hat{a}_v$ to $0$ and increases the counter of a neighbor $w$. The counter $\hat{a}_w$ must be less than $8\Delta$ at that time, and if it exceeds $8\Delta$, we will perform a counter repair on $w$ immediately. Thus, at any time, there is at most $1$ counter exceeding $8\Delta$, and its value is less than $8\Delta + \Delta = 9\Delta$.
\end{proof}

Next, we show that $\hat{a}_v$ and $a_v'$ behave very similarly by applying \Cref{lem:contractive_freedman} on the diagonal matrix $\EE' = \diag(\aa' - \hat{\aa})$. After some calculation, we see that its variance is controlled by $\max_v a'_v$, making the bound too loose once $a'_v$ becomes large. However, that is not our main focus; we want to prove that it never becomes too large in the first place. Thus, we use a stopped martingale argument that focuses only on the steps before any $a'_v$ gets too big. In this stopped martingale, the variance is always small, so \Cref{lem:contractive_freedman} gives a high-probability bound on it. We then extend the bound to the original sequence.

\begin{lemma}
    \label{lem:stopped_martingale_bound}
    With probability at least $1 - m^{-10}$, we have $\norm{\EE'} \leq 42\Delta \log m$ for any steps before the algorithm finishes the first $2m + 3$ refreshes.
\end{lemma}

\begin{proof}
    Let us define precisely how the counters are updated in each step. During the initial edge sampling, we always have $\aa' = \hat{\aa} = \veczero$. For any refresh, we only update the counters in the contraction step and leave them unchanged during the edge samplings. Thus, when vertex $u$ is contracted, we reset both $a'_u$ and $\hat{a}_u$ to $0$, draw a uniform random incident edge $e = uv \in E(u)$ to increase $\hat{a}_v$ by $\dd_G(u)$ (if $\dd_G(u) > 0$), and simultaneously increase $a'_w$ by $\mu_{uw}$ for all neighbors $w \sim u$.
    
    Now, contracting $u$ at step $i$ can be written as $\EE'_i = \PP_{u^\perp} \EE'_{i - 1} \PP_{u^\perp} + \ZZ'_i$, where $\ZZ'_i = \veczero$ if $\dd_G(u) = 0$, and otherwise
    \[
        \ZZ'_i = \left(\sum_{w \sim u} \mu_{uw}\ee_w\ee_w^\top\right) - \dd_G(u)\ee_v\ee_v^\top
    \]
    for an incident edge $e = uv \in E(u)$ drawn uniformly at random. For edge sampling (or after the algorithm terminates), we simply have $\EE'_i = \EE'_{i - 1}$. Since each neighbor $w$ has probability $\frac{\mu_{uw}}{\dd_G(u)}$ to be chosen, it is then straightforward to verify that $\E{\ZZ'_i \mid \calF_{i - 1}} = \veczero$. Moreover, as $\ZZ_i'$ is diagonal, we can immediately obtain $\norm{\ZZ'_i} \leq \dd_G(u) \leq \Delta$.

    Next, we calculate the variances $\WW'$ and $\VV'$. We can set $\WW'_i = \veczero$ for any edge sampling step or when $\dd_G(u) = 0$. For step $i$ that contracts $u$ with $\dd_G(u) > 0$ and any $w \sim u$, the $w$-th diagonal entry of $\E{{\ZZ'}_i^2 \mid \calF_{i - 1}}$ is at most
    \[
        \frac{\mu_{uw}}{\dd_G(u)} \cdot (\mu_{uw} - \dd_G(u))^2 + \left(1 - \frac{\mu_{uw}}{\dd_G(u)}\right) \cdot \mu_{uw}^2 = \mu_{uw}(\dd_G(u) - \mu_{uw}) < \Delta\mu_{uw}.
    \]
    Thus, we add at most $\Delta\mu_{uw}$ to the diagonal entries of each $w \sim u$. Since we also add $\mu_{uw}$ to each $a'_w$, we can use $\aa'$ to track $\VV'_i$ explicitly. That is, we have $\norm{\VV'_i} \leq \Delta\max_v a'_v$ for every $i$.
    
    Now, we apply a stopped process argument. Let $\varsigma'$ be the first step where any true counter $a'_v$ exceeds $44\Delta \log m$ and $\kappa \leq 8m^2$ be the number of steps it takes to finish the first $2m + 3$ refreshes (or terminate, whichever comes first), and define $\varsigma = \min\{\varsigma', \kappa\}$. Notice that for the first $\varsigma$ steps, the maximum value of $a_v'$ is at most $44\Delta \log m + \Delta < 45\Delta \log m$, so $\norm{\VV'_i} < 45\Delta^2 \log m$ for all $i \leq \varsigma$. Thus, applying \Cref{lem:contractive_freedman} gives that
    \begin{align}
        \Pr[\exists i \leq \varsigma \colon \norm{\EE'_i} \geq 42\Delta \log m] &\leq \Pr\left[\exists i \leq 8m^2 \colon \norm{\EE'_i} \geq 42\Delta \log m \wedge \norm{\VV'_i} \leq 45\Delta^2 \log m\right] \notag \\
        &\leq 2n(8m^2 + 1)\exp\left(-\frac{42^2}{118}\log m\right) < m^4 \cdot m^{-14} = m^{-10}. \label{eq:stopped_bound}
    \end{align}
    Lastly, suppose we really have $\norm{\EE'_i} < 42\Delta \log m$ for any $i \leq \varsigma$, which happens with probability at least $1 - m^{-10}$ by \eqref{eq:stopped_bound}. By \Cref{lem:sampled_counter_bound}, we always have $\hat{a}_v < 9\Delta \leq \Delta \log m$. Combining the two statements, we obtain that in the first $\varsigma$ steps, any $a'_v < 44 \Delta \log m$. Thus, by the definition of $\varsigma$, we must have $\varsigma = \kappa$, so $\norm{\EE'_i} < 42\Delta \log m$ before the algorithm finishes the first $2m + 3$ refreshes. This implies the claim.
\end{proof}

By combining \Cref{lem:sampled_counter_bound,lem:stopped_martingale_bound}, we can bound the true counters $a'_v$.

\begin{lemma}
    \label{lem:true_counter_bound}
    With probability at least $1 - m^{-10}$, every true counter satisfies $a'_v < 9\Delta + 42\Delta \log m < 43 \Delta \log m$ for any steps before the algorithm finishes the first $2m + 3$ refreshes.
\end{lemma}

\subsubsection{Putting everything together}

Lastly, we assemble the results to obtain the additive bound.

\begin{lemma}
    \label{lem:adjacency bound}
    With probability at least $1 - m^{-9}$, $\norm{\AA_H - \AA_G} \leq \frac{1}{2}\eta\Delta$ at every step of the algorithm.
\end{lemma}

\begin{proof}
    Suppose the algorithm terminates in $N$ steps. If $N < 8m^2$, then we define $\EE_i = \EE_{i - 1}$ and $\WW_i = \veczero$ for all $i > N$. Applying \Cref{lem:contractive_freedman} gives
    \begin{align}
        \Pr\left[\exists i \leq 8m^2 \colon \norm{\EE_i} \geq \frac{1}{2}\eta\Delta \wedge \norm{\VV_i} \leq \frac{44 \Delta\log m}{p}\right] &\leq 2n(8m^2 + 1)\exp\left(-\frac{\frac{1}{4}\eta^2\Delta^2}{88 \Delta \log m \cdot \frac{1}{p} + \frac{1}{3p}\eta\Delta}\right) \notag \\
        &\leq m^4 \exp\left(-\frac{3 \cdot 10^4 \log^2 m}{1056 \log m + 4\eta}\right) < m^{-10}. \label{eq:final_bound}
    \end{align}
    Now, if $\norm{\AA_H - \AA_G} > \frac{1}{2}\eta\Delta$ at some step, then one of the three bad events below must happen. First, the algorithm may perform at least $2m + 3$ refreshes (thus possibly use more than $8m^2$ steps). Next, during the first $2m + 3$ refreshes, some $a'_v \geq 43 \Delta \log m$ (thus possibly make $\norm{\VV_i} > \frac{44 \Delta\log m}{p}$ by \Cref{lem:counter_bounds_variance}). Lastly, there is a step $i \leq 8m^2$ causing $\norm{\EE_i} \geq \frac{1}{2}\eta\Delta$ and $\norm{\VV_i} \leq \frac{44 \Delta\log m}{p}$. However, using \eqref{eq:final_bound} and \Cref{lem:degree_refreshes,lem:true_counter_bound}, each of the three events happens with probability at most $m^{-10}$. Thus, by a union bound, the lemma holds with probability at least $1 - 3m^{-10} > 1 - m^{-9}$.
\end{proof}

Since we ensure $\norm{\DD_H - \DD_G} \leq \frac{1}{2}\eta\Delta$ after every $\Repair(\cdot)$, combining with \Cref{lem:adjacency bound} gives
\begin{corollary}
    \label{cor:additive_error}
    With probability at least $1 - m^{-9}$, we have $\norm{\LL_H - \LL_G} \leq \eta\Delta$ for the initial sparsifier and after processing each edge deletion.
\end{corollary}

\subsection{Proving the main theorem}

Now, we can prove \Cref{thm:mainExpander}.

\mainExpander*

\begin{proof}
    The guarantee $\norm{\LL_H - \LL_G} \leq \eta\Delta$ is shown in \Cref{cor:additive_error}.
    
    For the sparsifier size, notice that $\dd_H(u) \leq \dd_G(u) + \frac{1}{2}\eta\Delta < 2\Delta$ for any $u \in V$ after processing each deletion. Since every edge weight of $H$ is $\frac{1}{p}$, its number of edges is
    \[
        \frac{1}{2}\sum_{u \in V} \dd_H(u) \cdot p < \frac{1}{2} \cdot 2\Delta n p = 10^4 n \eta^{-2}\log^2 m = \tilde{O}_\eta(n).
    \]
    For the update time, let us also describe how we can implement \Cref{alg:initialize,alg:repair,alg:process_deletion}. We will use the subset sampling algorithm (see, e.g., \cite[Theorem 9.6]{bernstein2022adaptive}), so that with high probability, sampling a subset of $S$ where each element is chosen independently with probability $q$ can be done in $O(|S|q \log |S|)$ worst-case time. Now, to initialize the algorithm, we store the incident edges $E(u)$ of each vertex $u$ as a balanced binary tree, which takes $\tilde{O}(m)$ time. The initial sampling of $H$ can be done in $\tilde{O}(mp)$ time using subset sampling. For $\RefreshVertex(u)$, drawing a random incident edge (to increase a counter) can be done in $\tilde{O}(1)$ time using the balanced binary trees. The time of removing all sampled incident edges can be charged to their insertions. Resampling incident edges takes $\tilde{O}(\Delta p) = \tilde{O}_\eta(1)$ time, again by using subset sampling. All other operations are standard and can be done in $\tilde{O}(1)$ time. Lastly, \Cref{lem:degree_refreshes} shows that after $t$ edge deletions, we perform at most $2t + 3$ refreshes with high probability. Thus, the amortized update time per deletion is $\poly(\log m, \eta^{-1})$.
\end{proof}

\section*{Acknowledgment} 

We used ChatGPT 5.6, 6.0, 6.1 to assist with the design and proof of the algorithm. Both the algorithm and analysis were given in a one-shot response after one of the authors of this paper asked to use contractive matrix martingales to analyze and improve the algorithm in \cite{bernstein2022adaptive}. The algorithm and proof have been fully improved, rewritten, and organized by the authors for presentation. The authors verified the correctness and originality of all content, including references.

\newpage

\begin{refcontext}[sorting=nyt]
    \printbibliography
\end{refcontext}

\end{document}